\pdfoutput=1

\documentclass[aip,reprint,amsmath,amssymb,nofootinbib,floatfix]{revtex4-1}

\usepackage{graphicx} 
\usepackage{bm}

\begin{document}

\title[Effect of the Virtual Electron--Ion Pairs]%
{Effect of the Virtual Electron--Ion Pairs on the Efficiency of Recombination \\
in the Evolving Non-Ideal Plasmas}

\author{Yurii V. Dumin}
\email[Electronic mail: ]{dumin@pks.mpg.de, dumin@yahoo.com}
\affiliation{Lomonosov Moscow State University,
Sternberg Astronomical Institute, \\
Universitetskii prosp.\ 13, 119234 Moscow, Russia}

\date{26 December 2026}

\begin{abstract}
The rate of recombination affects dramatically the evolution of non-ideal
plasmas, particularly, the ultracold ones.
Unfortunately, an accurate numerical simulation of this process remains
a challenging task.
Along with a huge difference in the characteristic spatial and temporal scales
of motion of the free and bound electrons, it is unclear what is the exact
criterion of a recombination event if motion of the charged particles is
treated in the framework of classical mechanics.
Namely, how many electron--ion pairs identified by a certain number of
revolutions---according to the Lankin--Norman criterion---will ultimately
recombine into the neutral atoms?
To answer this question, we performed a series of simulations of such plasmas
by the method of ``scalable frames'' and analyzed in detail the resulting
trajectories.
It was found that about 1/3~of the pairs can be destroyed again due to
the multi-body interactions, while the remaining 2/3~of them will definitely
recombine to the ground-state atoms due to the quantum transitions.
Therefore, this 1.5~times discrepancy should be interpreted as the uncertainty
inherent to any classical treatment of the recombination; and it can be
resolved only by a self-consistent quantum analysis.
\end{abstract}

\maketitle

\section{Introduction}
\label{sec:Intro}

We shall discuss below the moderately- or strongly-couples plasmas with
the electron coupling parameter
\begin{equation}
{\Gamma}_e = \frac{e^2}{a k_{\rm B} T_e} \sim 0.1{-}1 \, ,
\label{eq:Gamma_def}
\end{equation}
where
$ e $~is the electron charge,
$ T_e $~is the electron temperature,
$ a $~is the characteristic interparticle separation, and
$ k_{\rm B} $~is Boltzmann constant.
Next, de~Broglie wavelength~$ {\lambda}_{\rm dB} $ of the electrons is assumed
to be much smaller than the characteristic separation~$ a $, so that
the entire dynamics can be well described in the classical approximation.
The most well-known example of such a system is the ultracold plasma, which
is actively studied in the magneto--optical traps since the early
2000s~\cite{Killian99,Gould01,Bergeson03,Killian07a,Killian07b}.

In fact, the possibility of existence of classical plasmas with
the considerable values of~$ {\Gamma}_e $ was questionable for a long time,
so that the respective simulations started already in the early 1990s,
i.e., a decade before the experiments.
Surprisingly, some of these simulations demonstrated a very low rate of
recombination, thereby suggesting an optimistic perspective for the existence
of ``metastable supercooled plasmas''; e.g. review~\cite{Mayorov94}.
Unfortunately, it was recognized at the same time that the extremely low
recombination rate obtained in the simulations might be suspicious, because
the bound electron--ion pairs could be destroyed either ``physically''
(e.g., due to collisions with walls of the simulation box) or just by
the numerical errors of integration~\cite{Ignatov95,Mayorov95}.
In general, it should be kept in mind that modeling the recombination is
a subtle issue, so that any event of formation or destruction of the captured
electron state should be analyzed very carefully against the numerical errors.
Just this approach will be pursued below in Sec.~\ref{sec:Trajectories}.

Yet another problem in simulation of the realistic ultracold plasmas is that
the corresponding experiments are commonly conducted with the plasma clouds
expanding freely to vacuum~\cite{Killian99,Killian07b} and, thereby,
experiencing considerable variation of the macroscopic parameters (density,
temperature, etc.)
The earlier simulations were usually performed either for a series of
fixed-size boxes with the predefined macroscopic
parameters~\cite{Niffenegger11} or in the infinite space without any boundary
conditions~\cite{Vikhrov20}.
Inaccuracy of the first approach is that recombination in the experimental
plasmas develops actually at the variable macroscopic parameters (in
the course of the plasma cloud expansion), so that the recombination rate
at any instant of time will not necessarily coincide with the corresponding
value in the conditions of local equilibrium (within a box of fixed size).
On the other hand, the simulations of the second kind (in the infinite space
without any boundaries) refer to the substantially non-uniform systems; and
it is rather difficult to extract from them, for example, the rate of
recombination at any specified density.
A rather promising remedy in this situation is to employ the method of
``scalable frames''~\cite{Dumin11,Dumin26}, where the simulation cell expands
with the average rate of expansion of the plasma cloud; and just this approach
will be used in the present study.

At last, the most important problem in treating the recombination on the basis
of classical equations of motion is the criterion of recombination
\textit{per se}.
Namely, following the well-known idea of three-body recombination in the ideal
plasmas~\cite{Massey56,Smirnov81}, it is commonly assumed that the charged
particles initially form a bound state due to the classical three- or
multi-body collisions.
Next, the corresponding electron---ion pair transforms to the ground-state
neutral atom due to the quantum radiative transitions.
In the case of ideal or weakly-nonideal plasmas, the first stage is much
slower than the second one, so that the entire rate of recombination is
determined just by the rate of formation of the ``classical'' pairs.

Unfortunately, this situation changes in plasmas with an appreciable Coulomb
coupling.
In such a case, the efficiency of formation of the bound electron--ion pairs
increases due to the stronger multi-body interactions.
But, on the other hand, the same multi-body interactions lead to much faster
disruption of the available pairs.
So, it becomes unclear how many pairs will survive for a sufficiently long
time for the quantum transitions really to occur.
A commonly-used approach---suggested by Lankin and
Norman~\cite{Lankin09a,Lankin09b} and subsequently followed by many other
researchers---is to take into account only the pairs where the electron
performed a certain minimal number of revolutions, e.g., 2 or~4.
In other words, it is assumed that any such electron will ultimately recombine
to the ground atomic state due to the quantum transitions.
In fact, this is just an empirical conjecture, which requires a much more
careful inspection; and it was the aim of the present work to undertake
the corresponding analysis.
As will be seen below, the uncertainty given by the ``virtual'' pairs,
which subsequently decay, can be noticeable---up to 1.5~times.

\section{The Method of Simulations}
\label{sec:Method}

The method of simulation employed in the present work is described in detail
in our preceeding paper~\cite{Dumin26}.
Namely, we deal with the Ewald-like system, where the ``basic'' simulation
cell is supplemented in all directions by the infinite number of ``mirror''
cells.
So, Coulomb interactions are taken into account not only between the particles
in the basic cell but also with all their mirror images (see Fig.~2
in~paper\cite{Dumin26}).
The corresponding forces, acting on the specified particle, are calculated
shell by shell until the required accuracy of convergence of the Coulomb sums
is achieved (see Fig.~3 in~paper\cite{Dumin26}).

To mitigate the problem of considerable change in the size of the system
(roughly speaking, by 50~times in the realistic experiments), we introduce
the ``scalable'' reference frame.
Namely, let us assume that the size of the basic cell increases linearly with
time,
\begin{equation}
L(t) = L_0 + u_0 \, t \, ,
\label{eq:cell_exp}
\end{equation}
which corresponds to the stage of inertial expansion, when the most part of
the initial thermal energy of the gas was transformed to the kinetic energy of
its macroscopic motion.
Then, the characteristic interparticle separation will increase by the same
law:
\begin{equation}
\tilde{l}(t) = L(t) / (2 N)^{1/3}
\label{eq:l_def}
\end{equation}
(where $ N $~is the number or particles of each kind in the basic cell); and
it is convenient to normalize all distances just to this time-dependent
quantity.
The time itself will be normalized to the characteristic period of
oscillations of an electron at $ t\,{=}\,0 $:
\begin{equation}
\tau = m_e^{1/2} \, \tilde{l}_0^{\,3/2} {\big /} e \, ,
\label{eq:tau_def}
\end{equation}
where $ m_e $ and $ e $~are the electron mass and charge.

As a result, the standard equation of motion of the $i$'th electron,
\begin{equation}
m_e \frac{d^2 \mathbf{r}_i}{dt^2} = \mathbf{F}_i
\label{eq:motion_orig}
\end{equation}
(where $ \mathbf{F}_i $~is the Coulomb force calculated by the Ewald-like
procedure outlined above)
in the ``scalable'' (expanding) reference frame will take the following
form:
\begin{equation}
\frac{d^2 \mathbf{r}_i^*}{dt^{*2}} +
  \frac{2u_0^*}{1 + u_0^*t^*} \, \frac{d \mathbf{r}_i^*}{dt^*} =
  \frac{1}{(1 + u_0^*t^*)^3} \, \mathbf{F}_i^* .
\label{eq:motion_norm}
\end{equation}
Here, the normalized coordinates and time are marked by asterisks, and
$ u_0^* = u_0 \tau / L_0 $~is the dimensionless velocity of the macroscopic
plasma expansion.
As is seen from Eq.~(\ref{eq:motion_norm}), effect of the overall expansion
manifests itself in the scalable reference frame as an effective dissipative
(``viscous'') force, proportional to the particle velocity.
In fact, this is merely an alternative description of the adiabatic cooling
of the gas; a more detailed treatment of this correspondence can be found in
our earlier paper~\cite{Dumin11}.

At last, the set of the above-written equations is integrated numerically
in the box of fixed size~$ L^* = (2 N)^{1/3} $.
As usual the periodic boundary conditions are imposed at the walls of this box:
if some particle leaves the box through one of its walls, the identical
particle with the same velocity enters the box through the opposite wall.
The initial positions of both electrons and ions are specified by
the uniformly-distributed random numbers, while the electron velocities along
each coordinate are given by the Gaussian (or Maxwellian) distribution with
the room-mean-square deviation $ {\sigma}_{v0}^*\,{\propto}\,\sqrt{T_{e0}}$.
The ions are assumed to be infinitely heavy and, therefore, immobile with
respect to the co-moving (``scalable'') reference frame.
Since the potential (Coulomb) energy in the above-chosen dimensionless
variables is always about unity, the initial Coulomb coupling parameter
for electrons should evidently be
$ {\Gamma}_{e0}\,{\sim}\,1 / {\sigma}_{v0}^{*2} $.
All further details of the simulation procedure can be found in the preceding
paper~\cite{Dumin26}.

In the computations presented below in Sec.~\ref{sec:Trajectories} we used
a relatively small number of particles in the basic cell, $ N\,{=}\,10 $
(i.e., 10~electrons and 10~ions).
However, taken into account their ``mirror'' images, the total number of
particles employed in the calculation of the Coulomb forces~$ \mathbf{F}_i^* $
was huge---from several hundred thousand to several million.
Let us emphasize that the small number of particles in the basic cell was
especially convenient just for the analysis of the emerging electron--ion
pairs, because we had to inspect each electron trajectory manually.
The simulations were performed at $ u_0^*\,{=}\,0.1 $, a few different values
of the initial velocity dispersion~$ {\sigma}_{v0}^{*} $ (and, correspondingly,
the Coulomb coupling parameter~$ {\Gamma}_{e0} $), and various sets of
the initial random coordinates and velocities (e.g., 6~versions of the initial
conditions for each choice of the physical parameters).
The integration was conducted at the time interval $ t^*{\in}\,[0, 500] $.
According to formula~(\ref{eq:cell_exp}), this corresponds to the plasma
expansion, roughly speaking, by 50~times, which is in agreement with realistic
experimental conditions.

\section{Types of the Trajectories}
\label{sec:Trajectories}

As was demonstrated in our previous paper~\cite{Dumin26}, the method of
scalable frames provides a reasonable simulation of the recombination in
the expanding ultracold plasmas; and the number of recombined atoms was
found to coincide with the experimental data~\cite{Killian01} up to
a factor about unity.
However, the method of identification of the bound electron--ion states
employed in that work was somewhat simplified.
In fact, it was based on the appearance of a few series of equidistant peaks
in the temporal dependence of the kinetic and/or potential energies for
a sample of electrons in the basic cell.
Then, each such series can be evidently associated with the formation of
a captured electron orbiting the corresponding ion; the peaks of energy
appearing near the pericenter of its orbit.

Unfortunately, such identification becomes unreliable if there are many
captured electrons, and their peaks can overlap and obscure each other.
Moreover, this method will not work if the electron orbit is approximately
circular, so that the peaks of energy are not formed at all.
Really, as follows from the present simulations, there are a few distinct
types of trajectories, and each of them should be analyzed individually.

\subsection{Infinite trajectories}
\label{subsec:Traject_inf}

\begin{figure}[t]
\includegraphics[width=1.0\columnwidth]{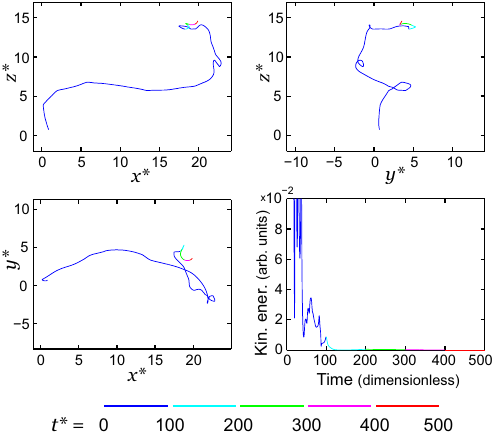}
\caption{\label{fig:Infinite}
Example of the infinite trajectory, corresponding to a free electron:
projections onto three coordinate planes and the plot of kinetic energy
as function of time.
The different colors (blue, cyan, green, magenta, and red) correspond to
the successive intervals of time in the course of the electron motion.}
\end{figure}

The most frequent type of the electron trajectories are, of course,
the ``infinite'' ones.
They correspond to the free electrons, which do not exhibit any signs of
capturing.
A typical example of such a trajectory is shown in Fig.~\ref{fig:Infinite}
The trajectory is restored (``unwrapped'') beyond the basic cell, and its
segments corresponding to the increasing time intervals are drawn in
different colors (blue, cyan, green, magenta, and red, successively).
As is seen in the right bottom panel, the relative (normalized) kinetic energy
substantially decreases in the course of time, so that the electron becomes
``frozen'' into the ``scalable'' simulation box.
From the physical point of view, this means that it begins to move with
average macroscopic velocity of the entire plasma.
The number of such trajectories will be denoted as~$ N_{\rm inf} $.

\subsection{Bounded trajectories surviving up to the end of simulation}
\label{subsec:Traject_bound_surv}

\begin{figure*}
\includegraphics[width=1.0\textwidth]{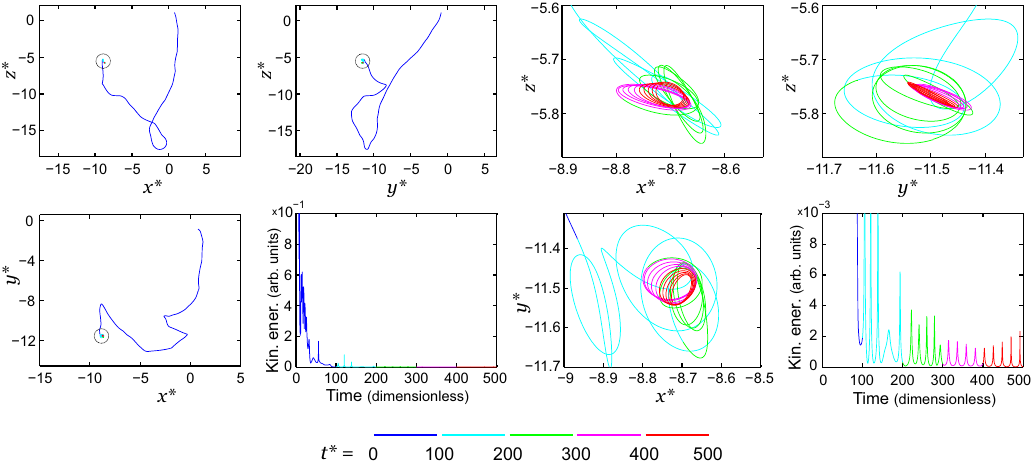}
\caption{\label{fig:Bound_surv}
The same as in Fig.~\ref{fig:Infinite} but for the electron becoming captured
at some instant of time and surviving up to the end of simulations.
The data are presented at two different scales:
an overall view (four panels on the left) and
a zoomed image of the region where the bound electron state is formed
(four panels on the right).
Dotted circles in the left-hand-side panels denote the spot of formation
of the bound state.}
\end{figure*}

The second---and most important---type of trajectories are the ones becoming
bounded at some instant of time and surviving up to the end of simulations;
see Fig.~\ref{fig:Bound_surv}.
As was already mentioned above, the captured electron motion manifests itself
as a series of equidistant peaks, which are seen in the enlarged plot of
kinetic energy.
It is reasonable to assume that such electron will ultimately recombine to
the ground atomic state due to the quantum transitions.
(To avoid misunderstanding, let us emphasize that---as distinct from
the earlier paper~\cite{Dumin26}---all plots of the kinetic energy in
the present work refer to the individual electrons rather than to a sample
of particles.)
The number of the corresponding trajectories will be denoted
as~$ N_{\rm bs} $ (bounded, survived).

\subsection{Unphysical trajectories, compromised by the close collisions}
\label{subsec:Traject_unphys}

\begin{figure}
\includegraphics[width=1.0\columnwidth]{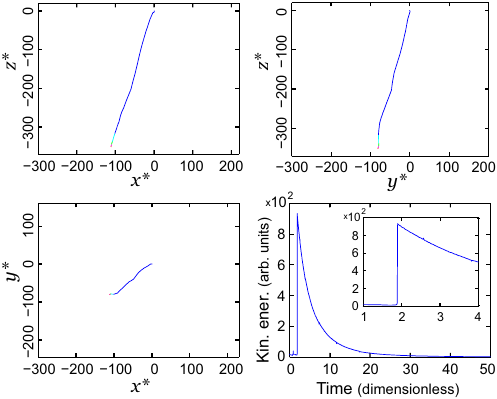}
\caption{\label{fig:Unphys}
The same as in Fig.~\ref{fig:Infinite} but for the electron trajectory
experiencing a close collision in the very beginning of simulations,
which makes the subsequent dynamics physically meaningless.
A characteristic asymmetric ``step'' in the electron kinetic
energy---indicating a failure of the integration procedure---is shown
in large scale in the inset in the bottom-right panel.}
\end{figure}

Since cold electrons begin to fall onto the nearest ions in the very
beginning of simulations, there may be sometimes the very close (head-on)
collisions that are not resolved by the integration algorithm.
As a result, the subsequent electron motion becomes physically meaningless,
and these cases should be rejected at all.
As follows from the detailed analysis of the numerical errors, such failure
of the integration procedure typically manifests itself as a sharp
asymmetric jump (or step) in the kinetic energy, which violates
the conservation of energy and results in the considerable ``artificial''
acceleration of the electron.
Really, as can be seen in Fig.~\ref{fig:Unphys}, the corresponding trajectory
represents almost a straight line, and its extension is an order of magnitude
greater than for other electrons.
The number of such ``unphysical'' cases is about~5\%.
They will be denoted as~$ N_{\rm uph} $ and excluded from the statistical
analysis in~Sec.~\ref{sec:Statistics}.

Let us mention that the criterion of rejection employed in the present paper
is not so stringent as in the work~\cite{Dumin11}, devoted to simulation of
the electron temperature.
Namely, we shall exclude from the analysis only the particular electron
trajectories, while in the above-cited paper the entire set of initial
conditions was rejected if at least one trajectory failed during
the integration.

\subsection{Bounded trajectories destroyed by the collective interactions}
\label{subsec:Traject_bound_destr}

\begin{figure}
\includegraphics[width=1.0\columnwidth]{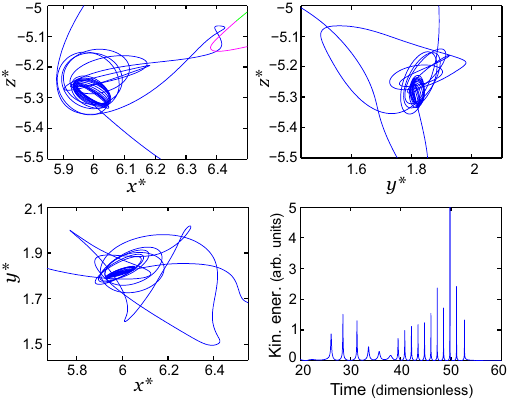}
\caption{\label{fig:Bound_collect}
The same as in Fig.~\ref{fig:Infinite} but for the electron becoming captured
at some instant of time and subsequently disrupted by the collective
interactions.}
\end{figure}

Yet another important case---with is relevant just to the analysis of
the ``virtual'' electron--ion pairs---are the electron trajectories
becoming bounded for a limited time (i.e., performing a finite number of
revolutions) and subsequently destroyed; see Fig.~\ref{fig:Bound_collect}.
The crucial question is, of course, if this trajectory was destroyed by
the physical processes (i.e., the multi-body interactions) or just by
the numerical errors, as is Sec.~\ref{subsec:Traject_unphys}?
As can be seen in the bottom right panel of the above-mentioned figure,
a sequence of equidistant peaks in the kinetic energy disappears
``smoothly'' (i.e., without the asymmetric step), so that the energy is
conserved.
Therefore, destruction of this bounded trajectory was not caused by
a head-on collision unresolved by the numerical algorithm.
So, this is a ``physical'' virtual pair, whose ultimate fate depends on
whether it manages to undergo a quantum transition to the ground atomic
state before breaking apart.
The number of such cases will be denoted as~$ N_{\rm bp} $ (bounded,
physical).
The criterion of boundness used in the present paper are 2~complete
revolutions.

\subsection{Bounded trajectories destroyed by the unresolved collisions}
\label{subsec:Traject_bound_unphys}

\begin{figure}
\includegraphics[width=1.0\columnwidth]{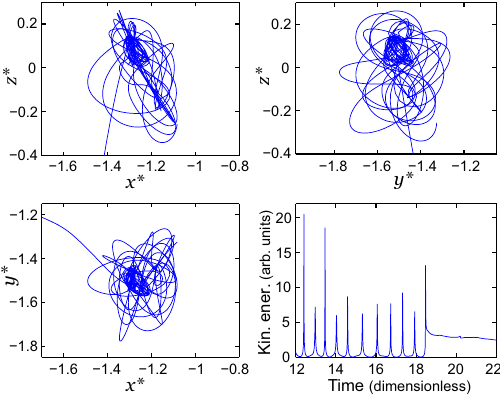}
\caption{\label{fig:Bound_unres}
The same as in Fig.~\ref{fig:Infinite} but for the electron becoming captured
at some instant of time and subsequently disrupted by the ``unphysical''
collision (unresolved by the integration procedure).}
\end{figure}

The last type of the trajectories appearing in our simulations correspond to
the case when the electron becomes captured for a limited time and
subsequently detached by a close ``unphysical'' collision, when the numerical
integration procedure fails.
Such a failure is also identified, as in Sec.~\ref{subsec:Traject_unphys}, by
a sharp asymmetric ``step'' in the kinetic energy; see the bottom right
panel in Fig.~\ref{fig:Bound_unres}.
The number of such trajectories in our simulations was below~2\%, and it is
denoted as~$ N_{\rm bu} $ (bounded, unphysical).
In fact, the corresponding electron--ion pairs were successfully formed but
subsequently destroyed merely by the numerical errors.
So, we shall treat them in the statistical analysis in
Sec.~\ref{sec:Statistics} as the successful recombination events, along
with the pairs surviving up to the end of the simulations~$ N_{\rm bs} $.

\section{Statistics}
\label{sec:Statistics}

\begin{table}[t]
\caption{\label{tab:Efficiency}
Efficiency of recombination (percentage of the recombined particles) at various
initial conditions.}
\medskip
\begin{tabular}{lcc}
\hline \hline
Initial electron  &
  $ {\sigma}_{v0}^{*} = 3.0 $ & $ {\sigma}_{v0}^{*} = 1.0 $ \\[-0.6ex]
parameters  &
  $ ( {\Gamma}_e \sim 0.1 ) $ & $ ( {\Gamma}_e \sim 1 ) $ \\[0.3ex]
\hline \\[-2.7ex]
Absolute efficiency (without  &
  $ 8.6\% \pm 3.9\% $  & $ 25.0\% \pm 6.7\% $  \\[-0.6ex]
the virtual pairs) \\[1ex]
Efficiency by Lankin--Norman  &
  $ 12.1\% \pm 4.6\% $  & $ 37.5\% \pm 8.2\% $  \\[-0.6ex]
criterion (with virtual pairs)  \\[0.5ex]
\hline \hline
\end{tabular}
\end{table}

As was already mentioned before, we performed simulations with 20~particles
in the basic cell (10~electrons and 10~ions) and used 6~versions of
the initial conditions for each set of the physical parameters.
So, the total number of the electron trajectories is
$ N_{\Sigma} = N_{\rm inf} + N_{\rm uph} + N_{\rm bs} + N_{\rm bp}
+ N_{\rm bu} $; but $ N_{\rm uph} $ of them were completely compromised by
the unresolved close collisions in the very beginning of simulations and,
therefore, should be excluded from the subsequent estimates.
Therefore, the ``absolute'' efficiency of recombination (i.e., the fraction of
recombined electrons) should be calculated as
\begin{equation}
{\eta}_{\rm abs} =
  \frac{ N_{\rm bs} + N_{\rm bu} }{ N_{\Sigma} - N_{\rm uph} } .
\label{eq:Eff_abs}
\end{equation}
On the other hand, the efficiency defined by the Lankin--Norman
criterion---when all electrons performing a certain minimal number of
revolutions (e.g.,~2) are taken into account---will be given by formula:
\begin{equation}
{\eta}_{\scriptscriptstyle \rm LN} =
  \frac{ N_{\rm bs} + N_{\rm bu} + N_{\rm bp} }{ N_{\Sigma} - N_{\rm uph} } .
\label{eq:Eff_LN}
\end{equation}
The corresponding values are presented in Table~\ref{tab:Efficiency}.

The difference between~$ {\eta}_{\rm abs} $
and~$ {\eta}_{\scriptscriptstyle \rm LN} $ is caused just by the ``virtual''
pairs, which perform a few revolutions and subsequently decay due to
the collective processes (multi-body interactions).
From the physical point of view, the ultimate fate of such virtual pairs
depends on the efficiency of quantum (radiative) transitions to the ground
atomic states.

\section{Discussion and Conclusions}
\label{sec:Discussion}

In summary, two distinctive features of our simulations of the expanding
non-ideal plasmas are:
\begin{enumerate}
\item
We employed the method of ``scalable frames'' to perform a self-consistent
modeling of the uniform plasma volume experiencing a considerable expansion
(up to 50~times in size).
In other words, the processes of recombination were simulated simultaneously
with variation of all other plasma parameters, such as the concentration,
temperature, etc.
\item
We carefully analyzed the individual electron trajectories, which enabled us
to identify the virtual electron--ion pairs, surviving for a limited time.
In the present study, this analysis was performed manually; but we expect that
in future it will be possible to employ the AI tools for processing a much
greater volume of data.
\end{enumerate}

As follows from Table~\ref{tab:Efficiency}, the efficiency of recombination
increases, roughly speaking, by 3~times with increase in the initial Coulomb
coupling parameter of electrons by one order of magnitude.
In both these cases, the recombination efficiency calculated by
the Lankin--Norman criterion turns out to be about 1.5~times greater than
the ``absolute'' value of the same quantity.
In other words, the virtual pairs give an additional
$ {\sim}50\% $~contribution to the rate of recombination.
The corresponding discrepancy should be interpreted as inherent uncertainty
of any classical modeling of recombination, which can be resolved only by
taking into account the quantum processes (namely, the rate of the radiative
transitions).

\subsection*{Acknowledgements}

I am grateful to
G.~S.~Demyanov,
P.~R.~Levashov,
S.~A.~Mayorov,
G.~E.~Norman,
B.~B.~Zelener,
B.~V.~Zelener, and
D.~I.~Zhukhovitskii
for fruitful discussions and valuable suggestions.
This study was conducted under the state assignment of
Lomonosov Moscow State University.

\subsection*{Conflict of interest}

The author has no conflicts to disclose.

\subsection*{Data availability}

The data that support the findings of this study are available
from the corresponding author upon reasonable request.


%

\end{document}